\documentclass[conference]{IEEEtran}
\IEEEoverridecommandlockouts
\usepackage{cite}
\usepackage{amsmath,amssymb,amsfonts}
\usepackage{algorithmic}
\usepackage{graphicx}
\usepackage{textcomp}
\usepackage[table]{xcolor}
\usepackage{float}
\usepackage{bm} 
\usepackage{comment} 
\usepackage{subcaption} 
\newcommand{\Jmat}{\mathbf{J}_{\perp}}
\def\BibTeX{{\rm B\kern-.05em{\sc i\kern-.025em b}\kern-.08em
    T\kern-.1667em\lower.7ex\hbox{E}\kern-.125emX}}

\usepackage[T1]{fontenc}
\usepackage[utf8]{inputenc}

\usepackage{amsmath}
\usepackage{amssymb}
\usepackage{amsfonts}
\usepackage{mathtools}
\usepackage{amsthm}
\usepackage{bm}
\usepackage{pgfplots}
\pgfplotsset{compat=1.18}
\usepackage{comment}
\usepackage{array}
\usepackage{booktabs}
\usepackage{multirow}
\usepackage{graphicx} 
\usepackage{array}
\usepackage{booktabs}
\usepackage{multirow}

\newcolumntype{C}[1]{>{\centering\arraybackslash}p{#1}}
\newcolumntype{L}[1]{>{\raggedright\arraybackslash}p{#1}}

\usepackage{graphicx}
\usepackage{subcaption}
\usepackage{float}

\usepackage{tikz}
\usetikzlibrary{arrows.meta,calc}
\definecolor{myblue}{RGB}{33,92,170}
\definecolor{myorange}{RGB}{230,140,40}
\definecolor{myred}{RGB}{204,66,44}
\definecolor{mypurple}{RGB}{140,90,190}

\usepackage{booktabs}
\usepackage{tabularx}
\usepackage{array}
\usepackage{multirow}
\newcolumntype{C}[1]{>{\centering\arraybackslash}p{#1}}

\usepackage{ragged2e}
\usepackage{enumitem}
\usepackage{url}
\usepackage{newunicodechar}
\newunicodechar{−}{\textminus}

\usepackage{tikz}
\usetikzlibrary{shapes.geometric, arrows.meta, positioning, fit, backgrounds}

\usepackage[hidelinks]{hyperref}

\begin{document}

\title{Reactive-Priority Current Limiting for LVRT of Synchronverters\\

\thanks{The work of A. Valadez is supported by the European Union's Horizon Europe research and innovation program under the Marie Sklodowska-Curie training network ModConFlex, contract number 101073558.}
}

\author{\IEEEauthorblockN{Alan Valadez}
\IEEEauthorblockA{\textit{School of Electrical and Computer Engineering} \\
\textit{Tel Aviv University}\\
Tel Aviv, Israel \\
alanva@tauex.tau.ac.il}
\and
\IEEEauthorblockN{George Weiss}
\IEEEauthorblockA{\textit{School of Electrical and Computer Engineering} \\
\textit{Tel Aviv University}\\
Tel Aviv, Israel \\
gweiss@tauex.tau.ac.il}
}

\maketitle

\begin{abstract}
Virtual synchronous machines (VSMs) enable grid-forming operation of
inverter-based resources, but converter overcurrent limits become
critical during point of common coupling (PCC) voltage sags, when grid
codes require low-voltage ride-through (LVRT) with reactive-current
support. This paper proposes a PCC-voltage-attached current limiter
that maps the synchronverter virtual current to a feasible current
reference without a phase-locked loop (PLL) or a PCC-voltage-aligned
$dq$ frame. The virtual current is decomposed by instantaneous
projections onto the measured PCC voltage vector and its orthogonal
direction, yielding its active-direction and voltage-support
(reactive) components. Sag-dependent schedules de-load the active
(voltage-parallel) component and request reactive current in a
grid-code-inspired manner. A feasibility stage guarantees
$\|\bm{i}_{\mathrm{ref}}\|\le I_{\lim}$ via circular scaling in normal
operation and reactive-priority allocation during LVRT, with deep-sag
safeguards. Simulations of a single-machine system under balanced
three-phase faults demonstrate bounded currents and reactive-priority
behavior.
\end{abstract}


\section{Introduction}
Virtual synchronous machine (VSM) control is increasingly adopted for
inverter-based resources (IBRs) because it enables grid-forming
operation, i.e., voltage-source behavior and synchronization through
power-balance mechanisms rather than through a phase-locked loop (PLL)
\cite{musca2022energies}. Despite its potential for weak-grid support
and standalone operation, several technical challenges still limit
large-scale deployment \cite{zhang2021jmpsce}.

Short-circuit-induced PCC voltage sags can cause severe VSM
overcurrents: in grid-forming (voltage-controlled) mode, a PCC-voltage
collapse creates a large voltage mismatch across the filter/line
impedance, which directly translates into large current.  Since
converter short-term overcurrent capability (typically
$110\%$--$150\%$) is far below that of synchronous generators (often
$>1000\%$) \cite{du2020tpd}, dedicated current limiting is essential
to protect semiconductor devices while maintaining synchronization and
providing fault current support \cite{kustanovich2023}, often with
reactive-current priority \cite{mohammed2023gfp}.

Modern grid codes impose low-voltage ride-through (LVRT) obligations:
IBRs must (i) enforce strict current limitation, (ii) remain connected
according to voltage--time ride-through envelopes, and (iii)
contribute fault current to support voltage recovery
\cite{ordono2024rser, miteco2020ted749, vdefnn2018arn4120,
ieee2800_2022}. Grid codes further specify a deadband around nominal
voltage and a piecewise-linear reactive current
characteristic. Outside the deadband, the reactive-current request is
commonly written in per-unit as $i_{q,\mathrm{pu}}^{req} = k\,\Delta
v_{\mathrm{pu}}$ (with saturation at the current capability), so $k$
is a dimensionless slope (p.u./p.u.). For example, German practice
uses a $\pm 0.1$~p.u. deadband and recommends $2 \le k \le 6$
\cite{singh2025compeleceng, eonnetz2006gridcode}.

These requirements define a constrained current-reference problem:
during a sag, the converter must deliver voltage-support current under
a hard magnitude limit. In VSMs, the internal $dq$ axes are not
necessarily aligned with the PCC voltage, so ``active/reactive''
components defined in $dq$ can become physically ambiguous and
misallocate the limited current. This motivates a frame-invariant
limiter that defines active-direction and voltage-support (reactive)
currents directly from the PCC voltage vector.

Motivated by projection-based protection mechanisms presented in
\cite{Reissner2026HVDC, valadez2025ecce}, this paper proposes a
\emph{PCC-voltage-attached} current-limiting system (limiter) that
reshapes the synchronverter \emph{virtual current}. The virtual
current is decomposed into a voltage-parallel (active) component and a
voltage-orthogonal (reactive) component via instantaneous projection
onto the PCC voltage vector. Sag-dependent schedules de-load the
active component and command voltage-support current, while a
closed-form feasibility stage guarantees $\|\bm{i}_{\mathrm{ref}}\|\le
I_{\lim}$: circular scaling in normal operation and reactive-priority
allocation during LVRT \cite{ordono2024rser, singh2025compeleceng}.

In our previous work, we introduced virtual friction and constrained
angle control, showing that a synchronverter can remain connected
without losing synchronism under severe disturbances
\cite{valadez_vf_cac}. The present paper complements that foundation
by focusing on the current-reference under strict current limits
during PCC voltage sags.

Contributions are: i) a PCC-voltage-attached decomposition that is
independent of the internal $dq$ orientation; 
ii) an LVRT scheduling interface consistent with deadband +
proportional support; and iii) a closed-form feasibility map
guaranteeing $\|\bm{i}_{\mathrm{ref}}\|\le I_{\lim}$ with reactive
priority and deep-sag safeguards.

The paper is organized as follows: Section~II recalls how the virtual
current is generated in the synchronverter algorithm; Section~III
presents the proposed method; Section~IV provides simulation results.

\section{Synchronverter control in brief}
\label{sec:sync_brief}

\begin{figure}[!h]
  \centering \includegraphics[width=0.50\textwidth]{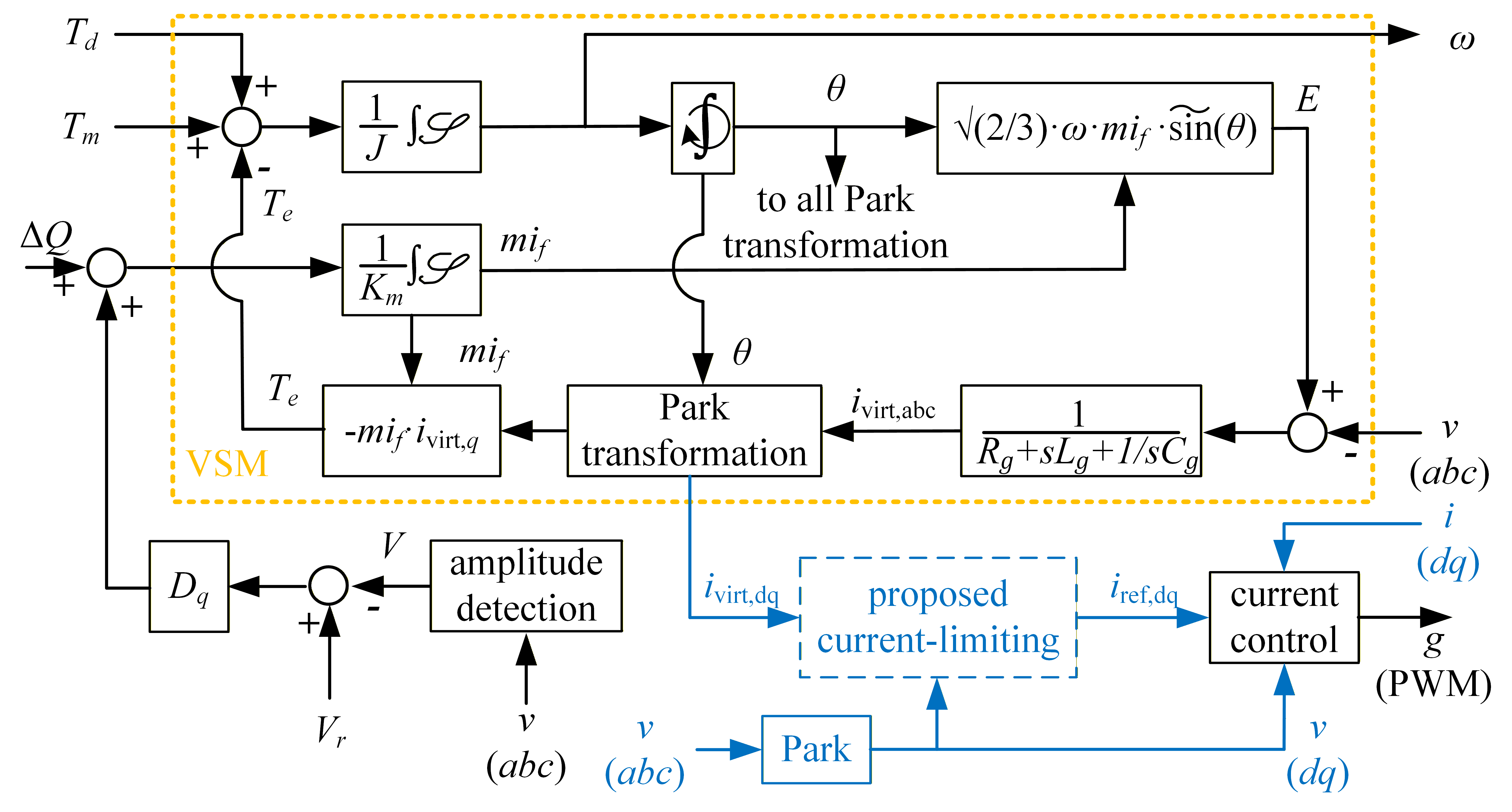}
  \caption{Synchronverter control architecture and location of the
  proposed current limiter. The outer VSM generates a virtual current
  $\bm{i}_{\mathrm{virt},dq}$, which is reshaped into the feasible
  reference $\bm{i}_{\mathrm{ref},dq}$ for the current controller. The
  block leading from $\omega$ to $\theta$ is a modulo $2\pi$
  integrator.}  \label{fig:sync_overview}
\end{figure}

The VSM considered in this work is a \emph{synchronverter} that
emulates key synchronous generator (SG) behaviors
\cite{zhong2011,kustanovich2023}. Fig.~\ref{fig:sync_overview}
outlines the control architecture and indicates where the proposed
PCC-voltage current-limiting is inserted. The synchronverter
comprises: (i) a swing-equation loop that generates the internal
frequency $\omega$ and virtual rotor angle $\theta$, and (ii) an
excitation (voltage/reactive-power) loop that regulates the
synchronous internal voltage magnitude
\cite{zhong2011,kustanovich2023}. The angle $\theta$ is used for the
Park transformations; hence, no PLL is required for frame alignment.

A key signal in this paper is the \emph{virtual stator current}
$\bm{i}_{\mathrm{virt}}$, produced by a virtual impedance driven by
the voltage difference between the synchronous internal voltage
$\bm{e}$ and the measured PCC voltage $\bm{v}$
(Fig.~\ref{fig:sync_overview}). The virtual current is a conceptual
reference internal to the synchronverter algorithm; the physical
converter current is the one tracked by the inner current
controller. Following \cite{kustanovich2023}, the virtual impedance is
implemented as a series $R_g$--$L_g$ branch with an additional large
virtual capacitor $C_g$ to attenuate DC current components. In phase
$a$, the virtual current $i_{\mathrm{virt},a}$ and capacitor charge
state $y_a$ satisfy
\begin{equation} \label{eq:virtual_current}
   \frac{d y_a}{d t} = i_{\mathrm{virt},a}, \qquad
   L_g \frac{d i_{\mathrm{virt},a}}{d t} + R_g i_{\mathrm{virt},a} + 
   \frac{y_a}{C_g} = e_a - v_a,
\end{equation}
and similarly for phases $b$ and $c$. The resulting virtual current is
Park transformed using $\theta$ to obtain $\bm{i}_{\mathrm{virt},dq}$.

In normal operation, $\bm{i}_{\mathrm{virt},dq}$ is used directly as a
reference for the fast current controller. Here, we interpose a
current limiter between the VSM outer loops and the current
controller. The current limiter takes $\bm{i}_{\mathrm{virt},dq}$ and
the measured PCC voltage expressed in the same orthonormal frame, and
generates a feasible reference $\bm{i}_{\mathrm{ref},dq}$ that (i)
enforces the hard current magnitude bound and (ii) implements
reactive-priority behavior during PCC voltage sags. The current
controller then tracks $\bm{i}_{\mathrm{ref},dq}$ and produces the
modulation signals for the pulse-width modulation (PWM) stage.

\section{Proposed PCC-Voltage Current Limiter} \label{sec:proposed}

The proposed limiter adapts the idea used for fast DC-voltage
protection in high-voltage direct current (HVDC) applications and wind
turbines \cite{Reissner2026HVDC,valadez2025ecce}: selectively
attenuating the current component parallel to the terminal
voltage. Here, the trigger and objective are different. The current
limiter is activated by an AC-side PCC sag indicator and reshapes the
synchronverter virtual current request to (i) implement LVRT
reactive-priority behavior and (ii) enforce a hard current magnitude
limit.

\begin{figure}[!h]
    \centering
    \includegraphics[width=0.4\textwidth]{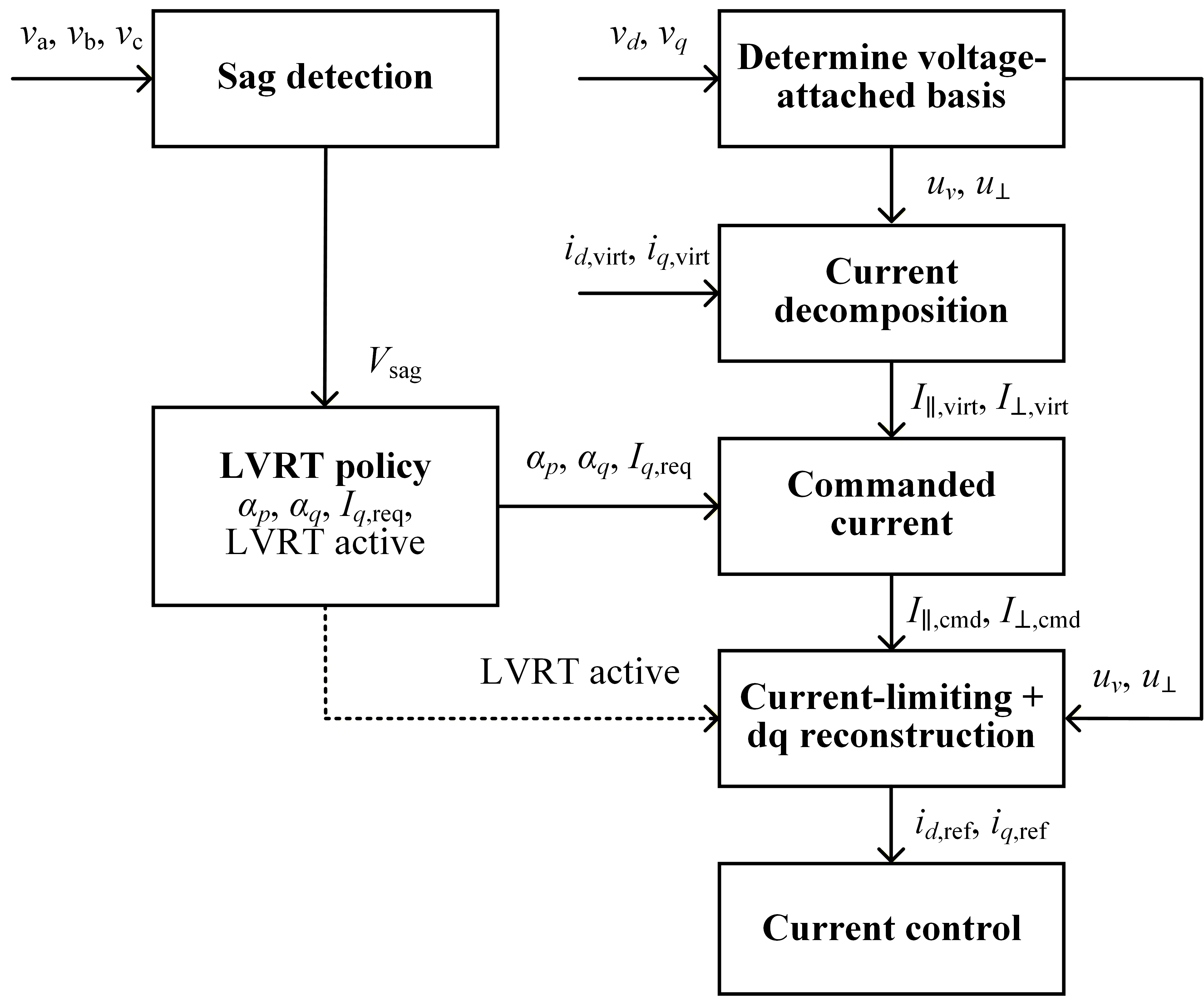}
    \caption{Block diagram of the proposed current-limiter.}
    \label{fig:block_diagram1}
\end{figure}

Fig.~\ref{fig:block_diagram1} summarizes the proposed current limiter. The measured PCC voltage is used both to detect sags and to define a voltage-attached orthonormal basis. The virtual current $\bm{i}_{\mathrm{virt}}$ is first reshaped according to an LVRT policy and then mapped to a feasible reference $\bm{i}_{\mathrm{ref}}$ satisfying $\|\bm{i}_{\mathrm{ref}}\|\le I_{\lim}$, with reactive priority when LVRT is active.

\subsection{Step 1: Sag detection}
\label{subsec:proposed_sag}
For balanced three-phase conditions, the sag depth is estimated from the instantaneous PCC voltage magnitude without requiring a PLL. Let $V_{\mathrm{pk}}:=\sqrt{\frac{2}{3}}\|\bm{v}_{dq}\|$ and define 
\begin{equation}
V_g = \frac{V_{\mathrm{pk}}}{V_{\mathrm{base,pk}}},\qquad
V_{\mathrm{sag}} = 1 - V_g,
\end{equation}
where $V_{\mathrm{base,pk}}=\sqrt{2}\,V_{\mathrm{nom}}$ (phase rms) and $V_{\mathrm{sag}}\in[0,1]$ increases with sag severity. Since $\|\bm{v}_{dq}\|=\|\bm{v}_{\alpha\beta}\|$ by orthonormal invariance, $V_{\mathrm{pk}}$ is independent of frame orientation and therefore independent of $\theta$.

\subsection{Step 2: LVRT policy schedules}
\label{subsec:proposed_policy}
\begin{figure}[t]
  \centering
  \begin{tikzpicture}[scale=1.0]

    \begin{axis}[
      width  = 0.95\columnwidth,
      height = 0.450\columnwidth,
      xmin=0, xmax=1.0,
      ymin=0, ymax=1.08,
      xlabel={$V_{\mathrm{sag}}$ (p.u.) \quad $0=$ healthy, $1=$ zero voltage},
      ylabel={Policy factors $\alpha_p,\,\alpha_q$},
      xlabel style={font=\footnotesize},
      ylabel style={font=\footnotesize},
      tick label style={font=\footnotesize},
      xtick={0, 0.2, 0.4, 0.6, 0.8, 1.0},
      ytick={0, 0.2, 0.4, 0.6, 0.8, 1.0},
      grid=both,
      grid style={line width=0.3pt, color=gray!30},
      major grid style={line width=0.4pt, color=gray!45},
      legend style={
        at={(0.97,0.97)},
        anchor=north east,
        font=\footnotesize,
        draw=gray!40,
        fill=white,
        row sep=1pt,
      },
      legend cell align=left,
      clip=false,
    ]

      \addplot[
        color  = teal,
        solid,
        thick,
        line cap = round,
      ] coordinates {
        (0.00, 1.0)
        (0.30, 1.0)
        (1.00, 0.0)
      };
      \addlegendentry{$\alpha_p$}

      \addplot[
        color  = orange!85!black,
        dashed,
        thick,
        line cap = round,
      ] coordinates {
        (0.00, 0.0)
        (0.10, 0.0)
        (0.40, 1.0)
        (1.00, 1.0)
      };
      \addlegendentry{$\alpha_q$}

      \draw[dashed, thin, black]
        (axis cs:0.10, 0) -- (axis cs:0.10, 1.08);
      \node[font=\scriptsize, rotate=90, above right,
            color=black, inner sep=1pt]
        at (axis cs:0.10, 0.54) {$V_{\mathrm{sag}}^{\mathrm{on}}$};

      \draw[dashed, thin, black]
        (axis cs:0.30, 0) -- (axis cs:0.30, 1.08);
      \node[font=\scriptsize, rotate=90, above right,
            color=black, inner sep=1pt]
        at (axis cs:0.30, 0.54) {$V_{\mathrm{sag}}^{\mathrm{deload}}$};

    \end{axis}
  \end{tikzpicture}
\caption{Illustrative LVRT schedules $\alpha_p(V_{\mathrm{sag}})$ and $\alpha_q(V_{\mathrm{sag}})$ with generic activation thresholds $V_{\mathrm{sag}}^{\mathrm{on}}$ and $V_{\mathrm{sag}}^{\mathrm{deload}}$ (dashed vertical lines). The specific parameter values used in the case study of Section~\ref{sec:results} are stated therein.}
  \label{fig:lvrt_policy}
\end{figure}
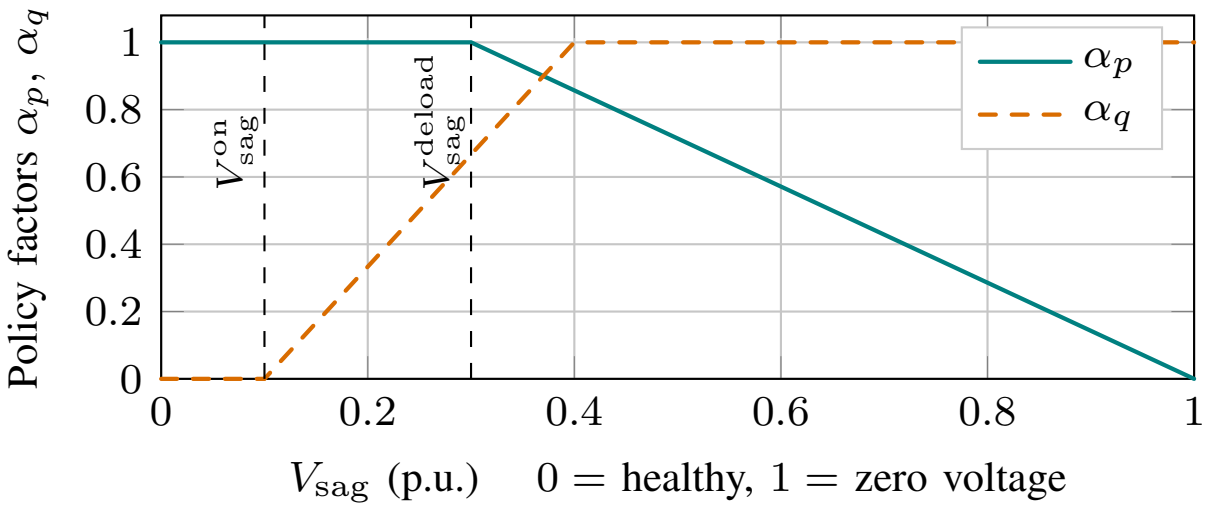

As $V_{\mathrm{sag}}$ increases, the current limiter should (i) de-load the voltage-parallel (active-direction) current to create headroom and (ii) request voltage-support (reactive) current injection. This LVRT policy is encoded through two scalar schedules: an active scaling $\alpha_p(V_{\mathrm{sag}})\in[0,1]$ and a reactive current request $I_{q,\mathrm{req}}(V_{\mathrm{sag}})$. We define the normalized reactive activation scaling $\alpha_q(V_{\mathrm{sag}})\in[0,1]$. 
The resulting characteristics are shown in Fig.~\ref{fig:lvrt_policy}.

LVRT is activated when $V_{\mathrm{sag}}$ exceeds $V_{\mathrm{sag}}^{\mathrm{on}}$, while active-current de-loading starts at $V_{\mathrm{sag}}^{\mathrm{deload}}$. The reactive current request follows a proportional law with slope $k\ge 0$ and cap $I_{q,\max}\le I_{\lim}$:

\begin{equation}
I_{q,\mathrm{req}}(V_{\mathrm{sag}})
=\min\!\Big(\max\!\big(k(V_{\mathrm{sag}}-V_{\mathrm{sag}}^{\mathrm{on}}),0\big),\,I_{q,\max}\Big),
\label{eq:Iq_req_clip}
\end{equation}
and
\begin{equation}
\alpha_q(V_{\mathrm{sag}})
=\frac{I_{q,\mathrm{req}}(V_{\mathrm{sag}})}{I_{q,\max}} \in [0,1].
\label{eq:alpha_q_norm}
\end{equation}

The reactive current request is implemented as a piecewise-linear characteristic with deadband and saturation, consistent with German grid-code-style LVRT current-support curves \cite{eonnetz2006gridcode}. In particular, a $\pm 0.1$~pu deadband around nominal voltage is adopted, beyond which reactive current increases proportionally with voltage deviation, with typical gain values reported in the range $2 \le k \le 6$, and saturates at the maximum available reactive current \cite{singh2025compeleceng, eonnetz2006gridcode}. 

Active-current de-loading uses the piecewise-linear schedule
\begin{equation}
\alpha_p(V_{\mathrm{sag}})=
\begin{cases}
1, & V_{\mathrm{sag}}\le V_{\mathrm{sag}}^{\mathrm{deload}},\\[2mm]
1-\dfrac{V_{\mathrm{sag}}-V_{\mathrm{sag}}^{\mathrm{deload}}}{1-V_{\mathrm{sag}}^{\mathrm{deload}}},
& V_{\mathrm{sag}}>V_{\mathrm{sag}}^{\mathrm{deload}}.
\end{cases}
\label{eq:alpha_p}
\end{equation}

\subsection{Step 3: Voltage-attached basis and decomposition}
\label{subsec:proposed_decomp}
The key idea is to define active and reactive current components with respect to the \emph{instantaneous PCC voltage direction}, rather than with respect to a preset $dq$ axis. Let $\bm v\in\mathbb{R}^2$ denote the PCC voltage expressed in the synchronverter internal $dq$ frame, and introduce the $90^\circ$ rotation operator
\[
\Jmat := \begin{bmatrix}0 & -1\\ 1 & 0\end{bmatrix}.
\]
For $\|\bm v\| \ge \varepsilon_v$, define the voltage-attached orthonormal basis
\begin{equation}
\bm u_v := \frac{\bm v}{\|\bm v\|}, \qquad \bm u_\perp := \Jmat\,\bm u_v .
\label{eq:uv_uperp_def_step3}
\end{equation}
If $\|\bm v\| < \varepsilon_v$, we hold $\bm u_v$ at its last valid value (deep-sag safeguard), and again set $\bm u_\perp:=\Jmat \bm u_v$.

Any current vector $\bm i\in\mathbb{R}^2$ expressed in the same frame can be decomposed as $\bm i = I_\Vert\,\bm u_v + I_\perp\,\bm u_\perp$, where the coefficients $I_\Vert$ and $I_\perp$ are obtained by inner products: 

\begin{equation}
I_\Vert := \bm u_v^\top \bm i,\qquad
I_\perp := \bm u_\perp^\top \bm i,
\label{eq:IdIq_def_step3}
\end{equation}
\noindent\emph{Remark:} $I_\Vert$ and $I_\perp$ should not be confused with the converter Park-frame $dq$ currents.

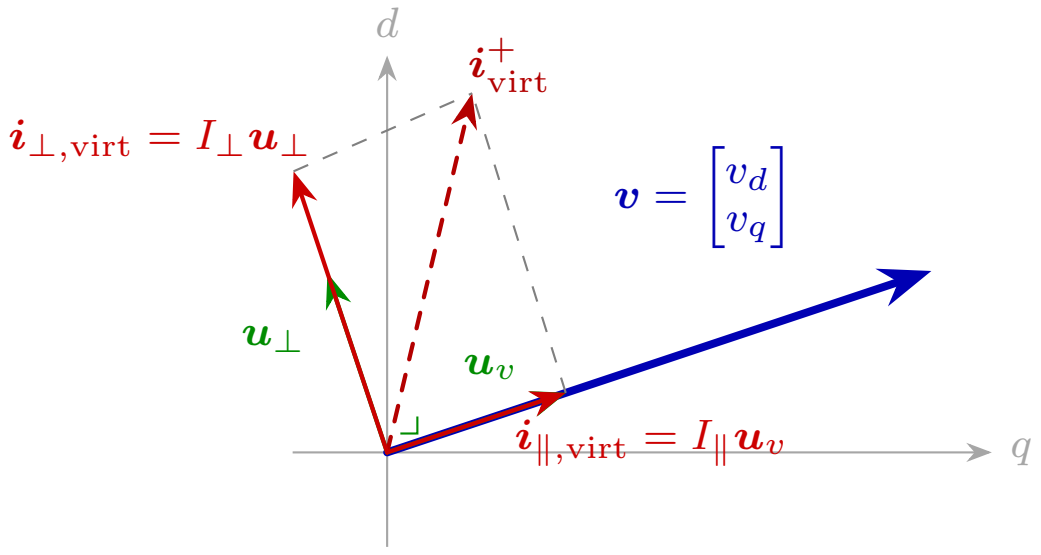
\begin{figure}[!t]
\centering
\begin{tikzpicture}[
    font=\footnotesize,
    >=Stealth,
    vec/.style    ={->, thick,      line cap=round},
    vecopt/.style ={->, very thick, line cap=round},
    axis/.style   ={->, thin, color=gray!70},
    rot/.style    ={->, thin},
    scale=1.25
]

\colorlet{posblue}  {blue!70!black}
\colorlet{basisgreen}{green!55!black}

\coordinate (O)      at (0,0);
\coordinate (Vplus)  at (2.88,0.96);
\coordinate (Uvp)    at (0.949,0.316);
\coordinate (Uperpp) at (-0.316,0.949);
\coordinate (Ivirt)  at (0.45,1.90);
\coordinate (Ipar)   at (0.945,0.315);
\coordinate (Iperp)  at (-0.495,1.487);

\draw[axis] (-0.5,0) -- (3.2,0) node[right]{$q$};
\draw[axis] (0,-0.5) -- (0,2.1) node[above]{$d$};

\draw[vec, posblue, line width=1.5pt] (O) -- (Vplus);
\node[posblue, anchor=west] at (1.1,1.35)
{$\bm{v} = \begin{bmatrix}v_d\\v_q\end{bmatrix}$};

\draw[vec, basisgreen] (O) -- (Uvp);
\node[basisgreen] at (0.55,0.45) {$\bm{u}_v$};

\draw[vec, basisgreen] (O) -- (Uperpp);
\node[basisgreen] at (-0.6,0.6) {$\bm{u}_\perp$};

\draw[basisgreen]
(0.07,0.10) -- (0.16,0.10) -- (0.16,0.19);

\draw[vec, red!70!black, dashed] (O) -- (Ivirt);
\node[red!70!black] at (0.65,2.05) {$\bm{i}^+_{\mathrm{virt}}$};

\draw[vec, red!80!black] (O) -- (Ipar);
\node[red!80!black] at (1.4,0.05) {$\bm{i}_{\parallel,\mathrm{virt}}=I_\parallel \bm{u}_v$};

\draw[vec, red!80!black] (O) -- (Iperp);
\node[red!80!black] at (-1.2,1.65) {$\bm{i}_{\perp,\mathrm{virt}}=I_\perp \bm{u}_\perp$};

\draw[dashed, gray] (Ipar) -- (Ivirt);
\draw[dashed, gray] (Iperp) -- (Ivirt);

\end{tikzpicture}

\caption{Voltage-attached decomposition of $\bm{i}_{\mathrm{virt}}$: $\bm{u}_v=\bm{v}/\|\bm{v}\|$, $\bm{u}_\perp=\Jmat\bm{u}_v$, and $\bm{i}_{\mathrm{virt}}=I_{\Vert,\mathrm{virt}}\bm{u}_v+I_{\perp,\mathrm{virt}}\bm{u}_\perp$.}
\label{fig:current_decom}
\end{figure}

$I_\Vert$ quantifies the voltage-parallel (active-direction) component and $I_\perp$ the voltage-orthogonal (voltage-support) component, as illustrated in Fig.~\ref{fig:current_decom}. By construction, $I_\perp>0$ corresponds to a current leading $\bm{v}$ by $90^\circ$ (reactive injection at the PCC) under generator-sign convention, whereas $I_\perp<0$ corresponds to reactive absorption.

We use the power-invariant $dq$ (Park) transform, so the instantaneous powers satisfy $ P := \bm v^\top \bm i\qquad $ and $ Q := -\,\bm v^\top \Jmat\,\bm i$. Therefore, $P=\|\bm v\|\,I_\Vert$ and $Q=\|\bm v\|\,I_\perp$. 

\subsection{Step 4: Commanded currents in the voltage-attached basis}
\label{subsec:proposed_cmd}
Let $(I_{\Vert,\mathrm{virt}},I_{\perp,\mathrm{virt}})$ denote the voltage-attached components of $\bm{i}_{\mathrm{virt}}$ (Step~3). The LVRT policy in Step~2 provides $\alpha_p$, $\alpha_q$, and the voltage-support current request $I_{q,\mathrm{req}}$. The \textit{commanded current components} are
\begin{equation}
I_{\Vert,\mathrm{cmd}} = \alpha_p\, I_{\Vert,\mathrm{virt}}, \qquad
I_{\perp,\mathrm{cmd}} = (1-\alpha_q)\, I_{\perp,\mathrm{virt}} + I_{q,\mathrm{req}}.
\end{equation}

Thus, $\alpha_q$ smoothly overrides the virtual voltage-support component with the grid-code reactive request as the sag deepens.

\subsection{Step 5: Hard current limit enforcement}
\label{subsec:proposed_limit}
This stage maps the \textit{commanded current components} $(I_{\Vert,\mathrm{cmd}},I_{\perp,\mathrm{cmd}})$ to feasible references $(I_{\Vert,\mathrm{ref}},I_{\perp,\mathrm{ref}})$ while guaranteeing the hard current magnitude limit
\begin{equation}
I_{\Vert,\mathrm{ref}}^2+I_{\perp,\mathrm{ref}}^2 \le I_{\lim}^2 .
\end{equation}
A small constant $\varepsilon>0$ prevents division by zero.

\textit{Normal mode (LVRT inactive):} 
In normal operation, the commanded direction is preserved and the reference current vector is scaled only if needed:
\begin{align}
I_{\mathrm{cmd}} &= \sqrt{I_{\Vert,\mathrm{cmd}}^2 + I_{\perp,\mathrm{cmd}}^2},\\
\gamma &= \min\!\left(1,\frac{I_{\lim}}{\max(I_{\mathrm{cmd}},\varepsilon)}\right),\\
I_{\Vert,\mathrm{ref}} &= \gamma\, I_{\Vert,\mathrm{cmd}}, \qquad
I_{\perp,\mathrm{ref}} = \gamma\, I_{\perp,\mathrm{cmd}}.
\end{align}

\textit{LVRT mode (reactive priority):} 
During LVRT, voltage-support current is prioritized by (i) enforcing nonnegative support injection and (ii) allocating the remaining current margin to the active-direction component:
\begin{align}
\tilde I_{\perp,\mathrm{cmd}} &= \max(I_{\perp,\mathrm{cmd}},0), \\
I_{\perp,\mathrm{ref}} &= \min(\tilde I_{\perp,\mathrm{cmd}}, I_{\lim}), \\
I_{\Vert,\max} &= \sqrt{\max(I_{\lim}^2 - I_{\perp,\mathrm{ref}}^2,\,0)}, \\
\gamma_p &= \min\!\left(1,\frac{I_{\Vert,\max}}{\max(|I_{\Vert,\mathrm{cmd}}|,\varepsilon)}\right), \\
I_{\Vert,\mathrm{ref}} &= \gamma_p\, I_{\Vert,\mathrm{cmd}} .
\end{align}

\subsection{Step 6: reconstruction of dq current references}
\label{subsec:proposed_reconstruct}
Finally, the feasible $dq$ reference is reconstructed from the voltage-attached basis as
\begin{align}
i_{d,\mathrm{ref}} &= I_{\Vert,\mathrm{ref}}\,u_{v,d} + I_{\perp,\mathrm{ref}}\,u_{\perp,d},\\
i_{q,\mathrm{ref}} &= I_{\Vert,\mathrm{ref}}\,u_{v,q} + I_{\perp,\mathrm{ref}}\,u_{\perp,q},
\end{align}

The mapping is algebraic, stateless, and inserted between the outer VSM loops and the inner current controller. It reshapes the injected current reference during LVRT and therefore can influence the overall closed-loop response through the changed power exchange.

\section{Case Study}
\label{sec:results}
This section validates the proposed PCC-voltage-attached current limiter under balanced three-phase PCC faults. Three properties are verified across two complementary fault severities: (i) correct LVRT triggering based on retained voltage; (ii) strict enforcement of the hard current magnitude limit; and (iii) reactive-priority allocation in the voltage-attached basis.

\begin{figure}[!t]
\centering
\includegraphics[width=0.45\textwidth]{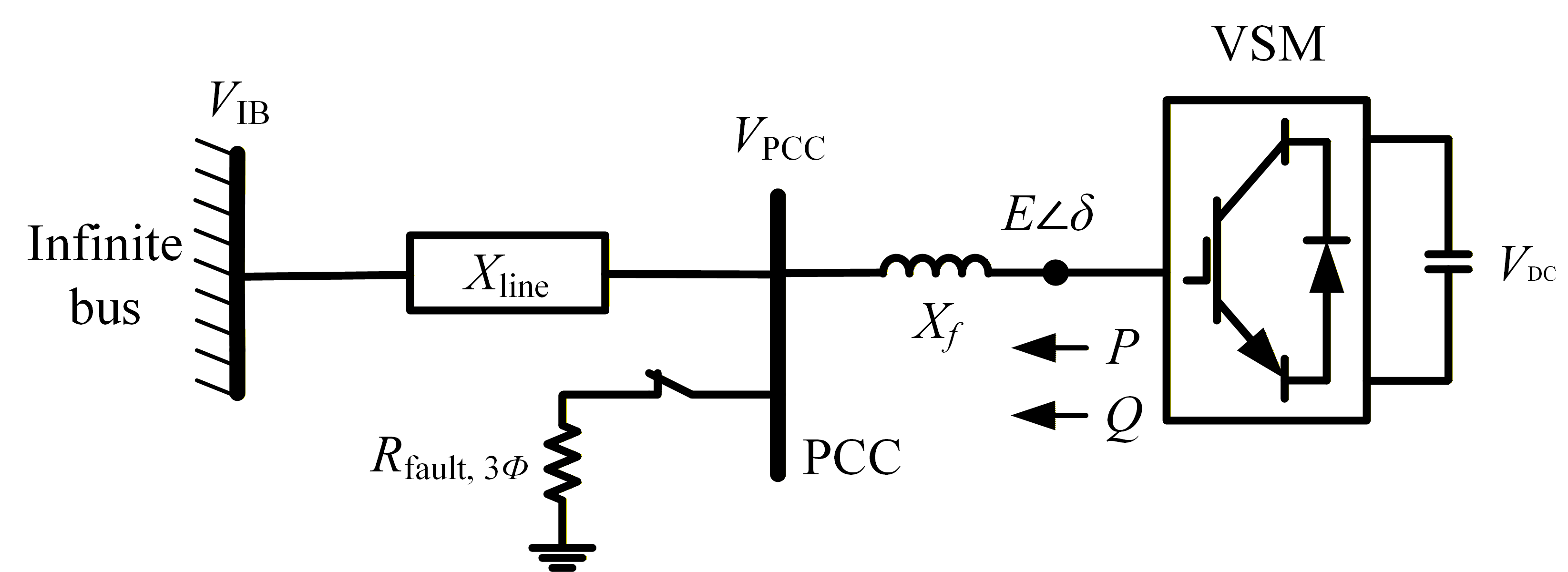}
\caption{Single-machine-infinite-bus test system used for LVRT evaluation. A balanced three-phase fault is applied at the PCC through $R_{\mathrm{fault}}$.}
\label{fig:SMIB}
\end{figure}

We consider the single-machine-infinite-bus (SMIB) system in Fig.~\ref{fig:SMIB}. Per-unit values are reported with respect to the converter bases $S_{\mathrm{base}}=P_{\mathrm{rated}}$ and $V_{\mathrm{base}}=V_{\mathrm{nom}}=230~\mathrm{V}$ (phase rms). A $P_{\mathrm{rated}}=10~\mathrm{kW}$ synchronverter is connected to an infinite bus through the line reactance $Z_{\mathrm{line}}=j\,0.3~\mathrm{pu}$. The system operates at $f_0=50~\mathrm{Hz}$ and is initialized at steady state with $P=0.8~\mathrm{pu}$ and $Q=0~\mathrm{pu}$. The synchronverter implementation includes virtual friction and constrained angle control \cite{valadez_vf_cac} to preserve angular stability during the fault interval. Simulations are performed in \textsc{Matlab/Simulink} using an average-switch model; the synchronverter structure and tuning follow \cite{zhong2011,kustanovich2023}.

Two three-phase fault severities are applied at the PCC, both initiated at $t_f=1~\mathrm{s}$ and cleared at $t_c=1.5~\mathrm{s}$:
\begin{enumerate}[label=(\roman*)]
    \item \emph{Case~1 — intermediate sag}: $R_{\mathrm{fault}}=0.6~\Omega$.
    \item \emph{Case~2 — deep sag}: $R_{\mathrm{fault}}=0.4~\Omega$.
\end{enumerate}

The LVRT schedules in Step~2 are parameterized by $V_{\mathrm{sag}}$ and activated when $V_{\mathrm{sag}}\ge V_{\mathrm{sag}}^{\mathrm{on}}$. We set $V_{\mathrm{sag}}^{\mathrm{on}}=V_{\mathrm{sag}}^{\mathrm{deload}}=0.1~\mathrm{pu}$, so active-current de-loading begins at LVRT activation. The reactive request $I_{q,\mathrm{req}}$ follows \eqref{eq:Iq_req_clip} with $k=2$ and $I_{q,\max}=I_{\lim}=1.2~\mathrm{pu}$, saturating at $V_{\mathrm{sag}}^{\mathrm{full}}=0.7~\mathrm{pu}$.

\subsection{Case 1: Intermediate sag}
\label{subsec:case1}
For $R_{\mathrm{fault}}=0.6~\Omega$, the retained PCC voltage settles at $V_g=0.48~\mathrm{pu}$ and $V_{\mathrm{sag}}=0.52~\mathrm{pu}$. The LVRT policy is fully active, with $(\alpha_p,\alpha_q)=(0.55,\,0.69)$ and $I_{q,\mathrm{req}}=0.82~\mathrm{pu}$. The voltage-attached components of the virtual current are $(I_{\Vert,\mathrm{virt}},\,I_{\perp,\mathrm{virt}})=(0.82,\,-1.39)~\mathrm{pu}$.

The limiter de-loads the parallel component to $I_{\Vert,\mathrm{ref}}=0.45~\mathrm{pu}$ and \emph{reverses the sign} of the orthogonal component, producing $I_{\perp,\mathrm{ref}}=+0.82~\mathrm{pu}$ in compliance with the reactive-injection request. The resulting magnitude $\|\bm{i}_{\mathrm{ref}}\|=0.94~\mathrm{pu}$ remains strictly below $I_{\lim}=1.20~\mathrm{pu}$. The allocation is therefore determined by the LVRT policy and not by magnitude saturation: the limiter actively redefines the direction of the reference vector to deliver grid-code-compliant reactive injection.

\subsection{Case 2: Deep sag}
\label{subsec:case2}
For $R_{\mathrm{fault}}=0.4~\Omega$, the retained voltage drops to $V_g=0.20~\mathrm{pu}$ and $V_{\mathrm{sag}}=0.80~\mathrm{pu}>V_{\mathrm{sag}}^{\mathrm{full}}$. The LVRT policy enters its most support-oriented regime: $(\alpha_p,\alpha_q)=(0.22,\,1.00)$ and $I_{q,\mathrm{req}}=I_{q,\max}=1.20~\mathrm{pu}$. The virtual current components are $(I_{\Vert,\mathrm{virt}},\,I_{\perp,\mathrm{virt}})=(0.82,\,-1.58)~\mathrm{pu}$.

The limiter suppresses the parallel component to $I_{\Vert,\mathrm{ref}}=0$ and redirects the entire available capacity to voltage support, yielding $I_{\perp,\mathrm{ref}}=+1.20~\mathrm{pu}$ and $\|\bm{i}_{\mathrm{ref}}\|=I_{\lim}=1.20~\mathrm{pu}$ exactly, without exceedance. The hard current limit is reached but not exceeded, and the saturated current vector is aligned with the direction required for voltage support.

\begin{table}[!t]
\caption{Validation results for the proposed PCC-voltage-attached limiter under the two balanced-fault severities.}
\label{tab:case_balanced}
\centering
\footnotesize
\setlength{\tabcolsep}{6pt}
\renewcommand{\arraystretch}{1.20}
\begin{tabular}{@{}l cc@{}}
\toprule
\textbf{Quantity} & \textbf{Case 1} & \textbf{Case 2} \\
\midrule
Fault resistance $R_{\mathrm{fault}}$ [$\Omega$] & $0.6$ & $0.4$ \\
Retained PCC voltage $V_g$ [pu] & $0.48$ & $0.20$ \\
Sag depth $V_{\mathrm{sag}}$ [pu] & $0.52$ & $0.80$ \\
\midrule
Scheduling coefficient $\alpha_p$ & $0.55$ & $0.22$ \\
Scheduling coefficient $\alpha_q$ & $0.69$ & $1.00$ \\
Reactive request $I_{q,\mathrm{req}}$ [pu] & $0.82$ & $1.20$ \\
\midrule
$I_{\Vert,\mathrm{virt}}$ [pu] & $0.82$ & $0.82$ \\
$I_{\perp,\mathrm{virt}}$ [pu] & $-1.39$ & $-1.58$ \\
$I_{\Vert,\mathrm{ref}}$ [pu] & $0.45$ & $0.00$ \\
$I_{\perp,\mathrm{ref}}$ [pu] & $+0.82$ & $+1.20$ \\
Reference magnitude $\|\bm{i}_{\mathrm{ref}}\|$ [pu] & $0.94$ & $1.20$ \\
\bottomrule
\end{tabular}
\end{table}

\begin{figure*}[!t]
    \centering
    \begin{subfigure}[b]{0.48\linewidth}
        \centering
        \includegraphics[width=\linewidth]{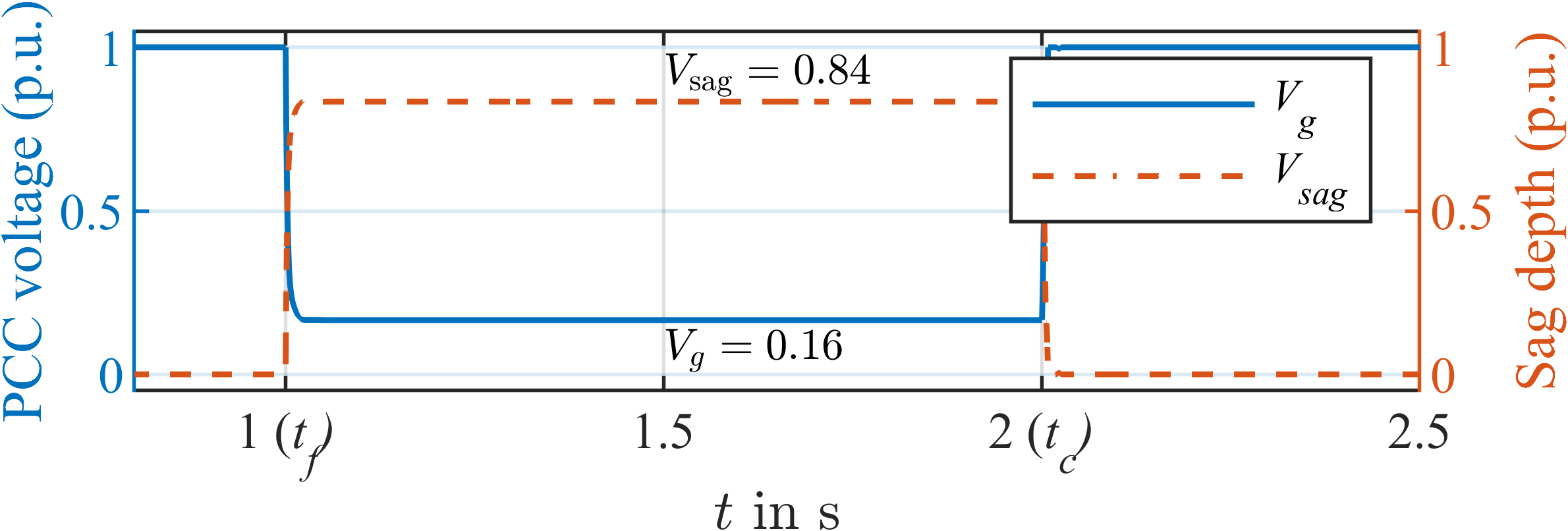}
        \caption{Case~1: $V_g$ and $V_{\mathrm{sag}}$.}
        \label{fig:case1_vsag}
    \end{subfigure}
    \hfill
    \begin{subfigure}[b]{0.48\linewidth}
        \centering
        \includegraphics[width=\linewidth]{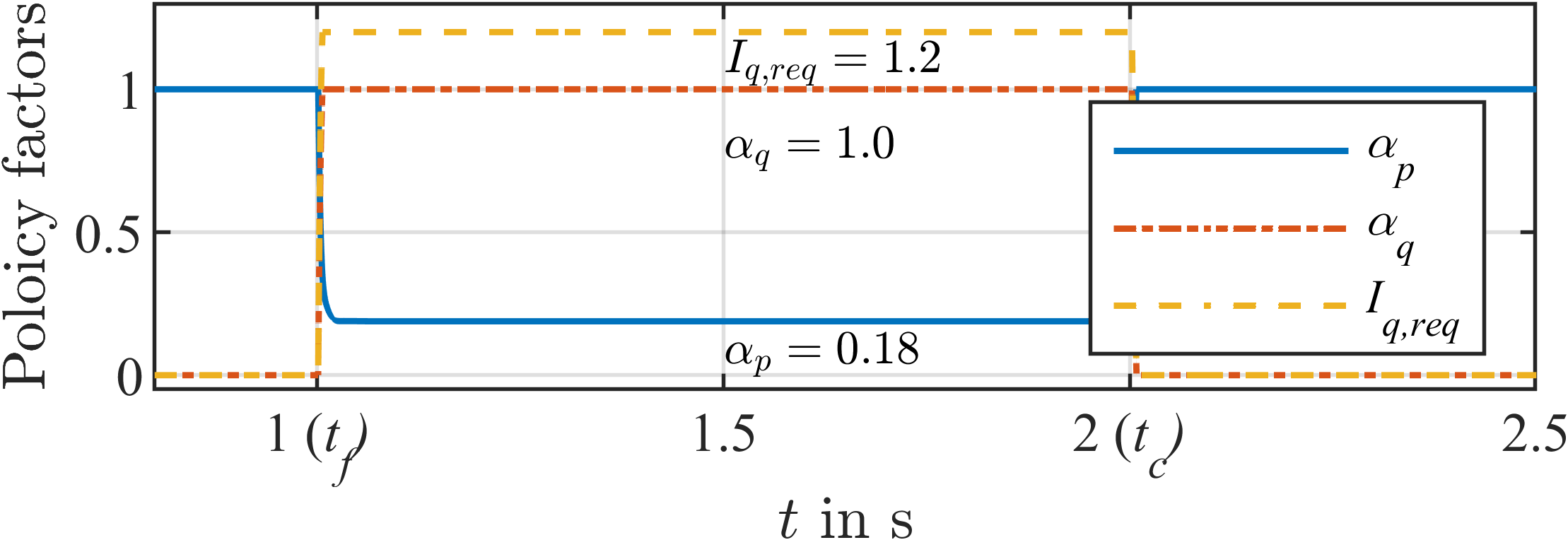}
        \caption{Case~1: LVRT schedules.}
        \label{fig:case1_policy}
    \end{subfigure}

    \vspace{0.4em}

    \begin{subfigure}[b]{0.48\linewidth}
        \centering
        \includegraphics[width=\linewidth]{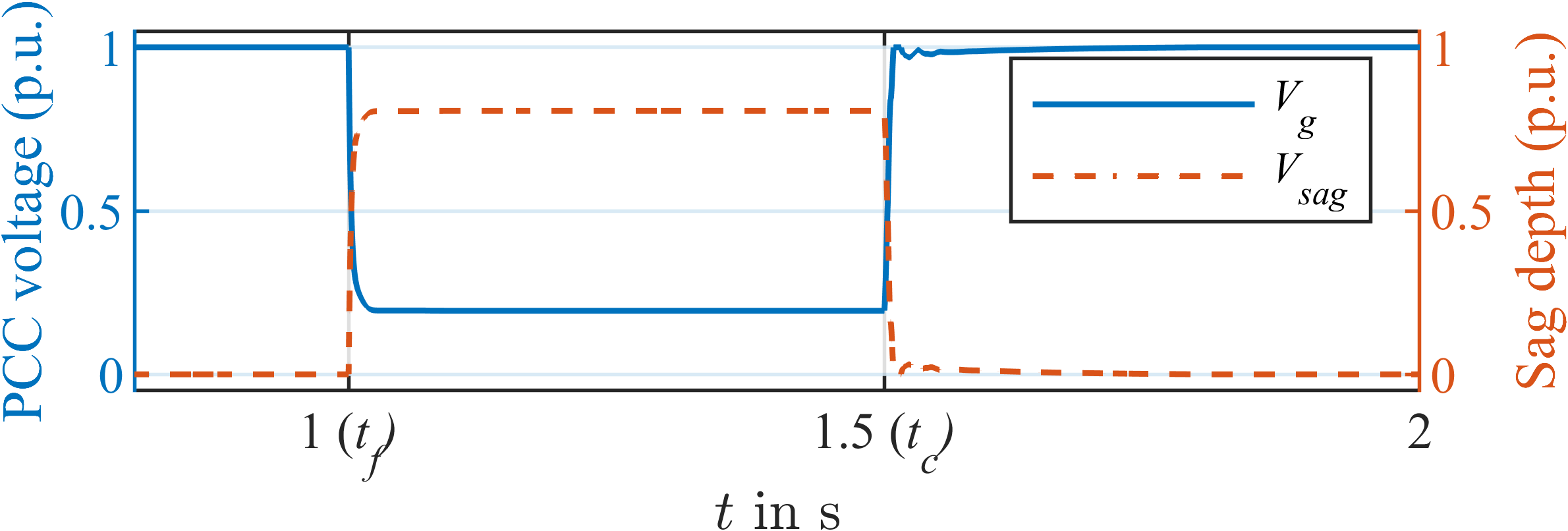}
        \caption{Case~2: $V_g$ and $V_{\mathrm{sag}}$.}
        \label{fig:case2_vsag}
    \end{subfigure}
    \hfill
    \begin{subfigure}[b]{0.48\linewidth}
        \centering
        \includegraphics[width=\linewidth]{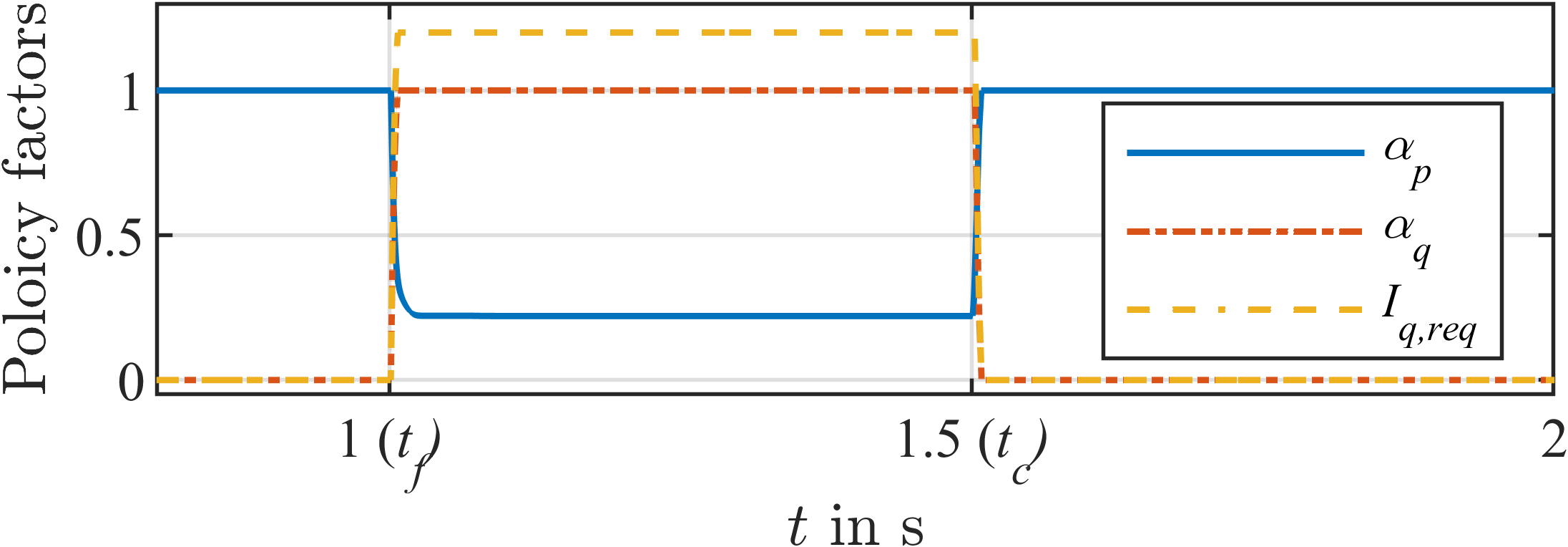}
        \caption{Case~2: LVRT schedules.}
        \label{fig:case2_policy}
    \end{subfigure}

    \caption{PCC voltage measurement and corresponding LVRT scheduling variables $\alpha_p$, $\alpha_q$, and $I_{q,\mathrm{req}}$ for the two fault severities.}
    \label{fig:vsag_policy_balanced}
\end{figure*}

\begin{figure*}[!t]
    \centering
    \begin{subfigure}[b]{0.48\linewidth}
        \centering
        \includegraphics[width=.9\linewidth]{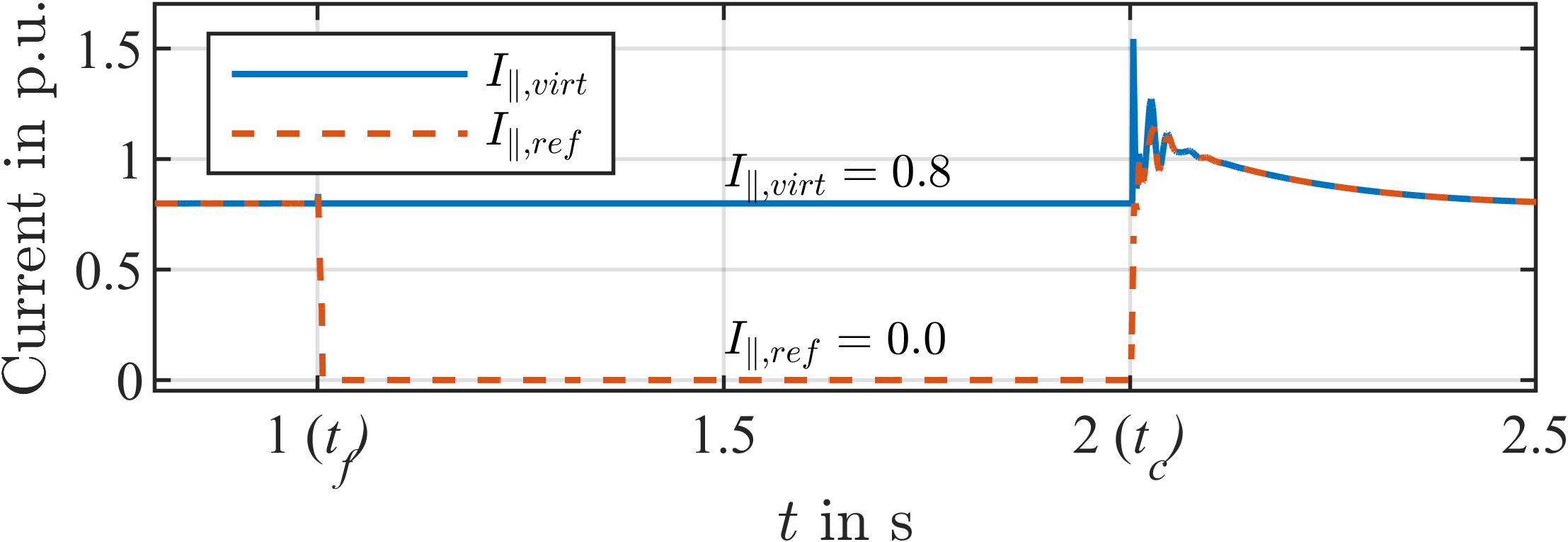}
        \caption{Case~1: parallel current, $I_{\Vert,\mathrm{virt}}$ and $I_{\Vert,\mathrm{ref}}$.}
        \label{fig:case1_ipar}
    \end{subfigure}
    \hfill
    \begin{subfigure}[b]{0.48\linewidth}
        \centering
        \includegraphics[width=.9\linewidth]{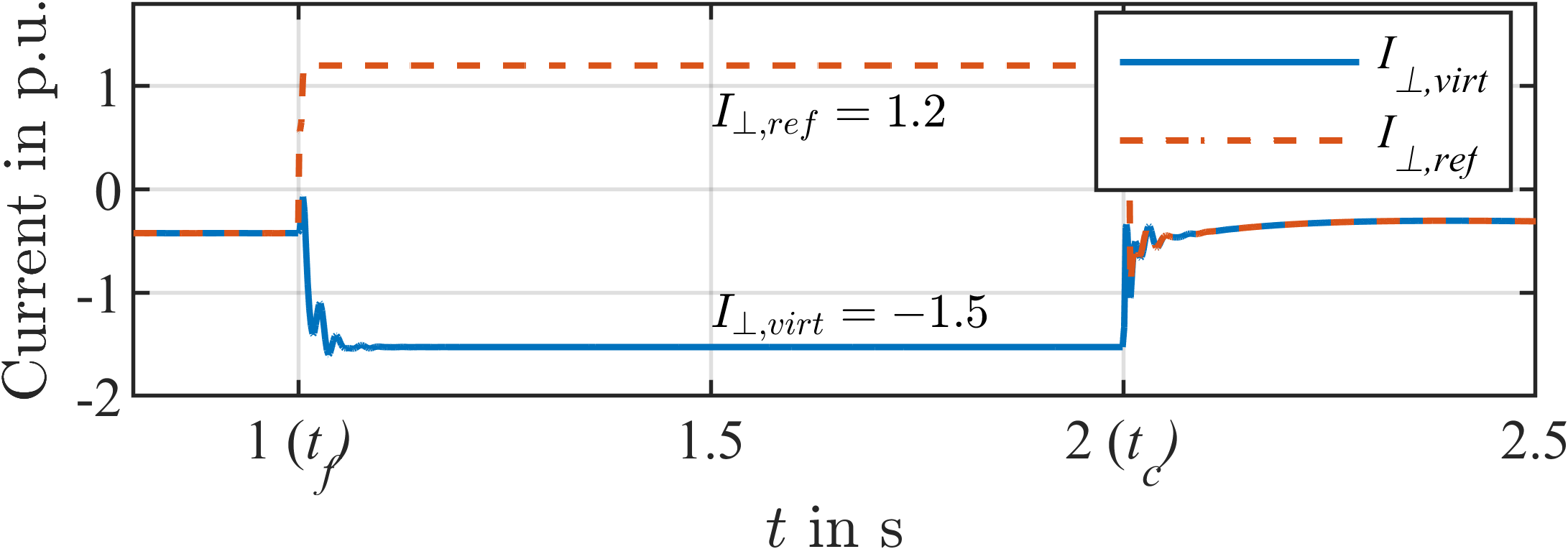}
        \caption{Case~1: orthogonal current, $I_{\perp,\mathrm{virt}}$ and $I_{\perp,\mathrm{ref}}$.}
        \label{fig:case1_iperp}
    \end{subfigure}

    \vspace{0.4em}

    \begin{subfigure}[b]{0.48\linewidth}
        \centering
        \includegraphics[width=.9\linewidth]{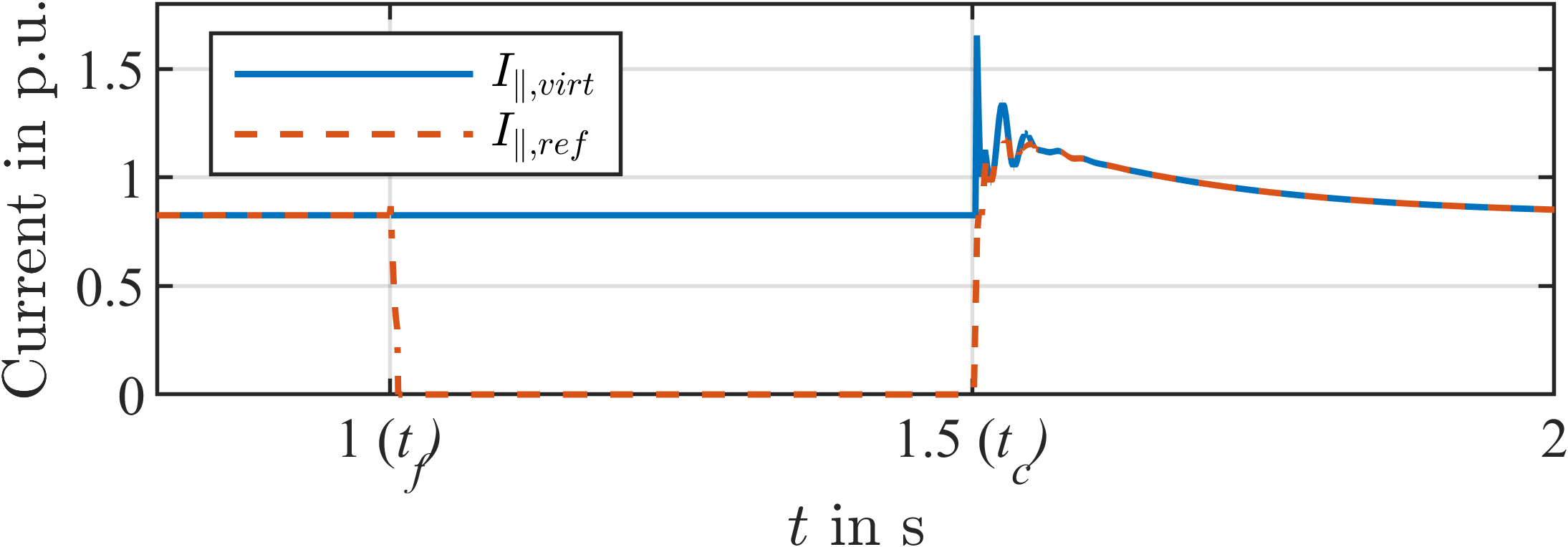}
        \caption{Case~2: parallel current, $I_{\Vert,\mathrm{virt}}$ and $I_{\Vert,\mathrm{ref}}$.}
        \label{fig:case2_ipar}
    \end{subfigure}
    \hfill
    \begin{subfigure}[b]{0.48\linewidth}
        \centering
        \includegraphics[width=.9\linewidth]{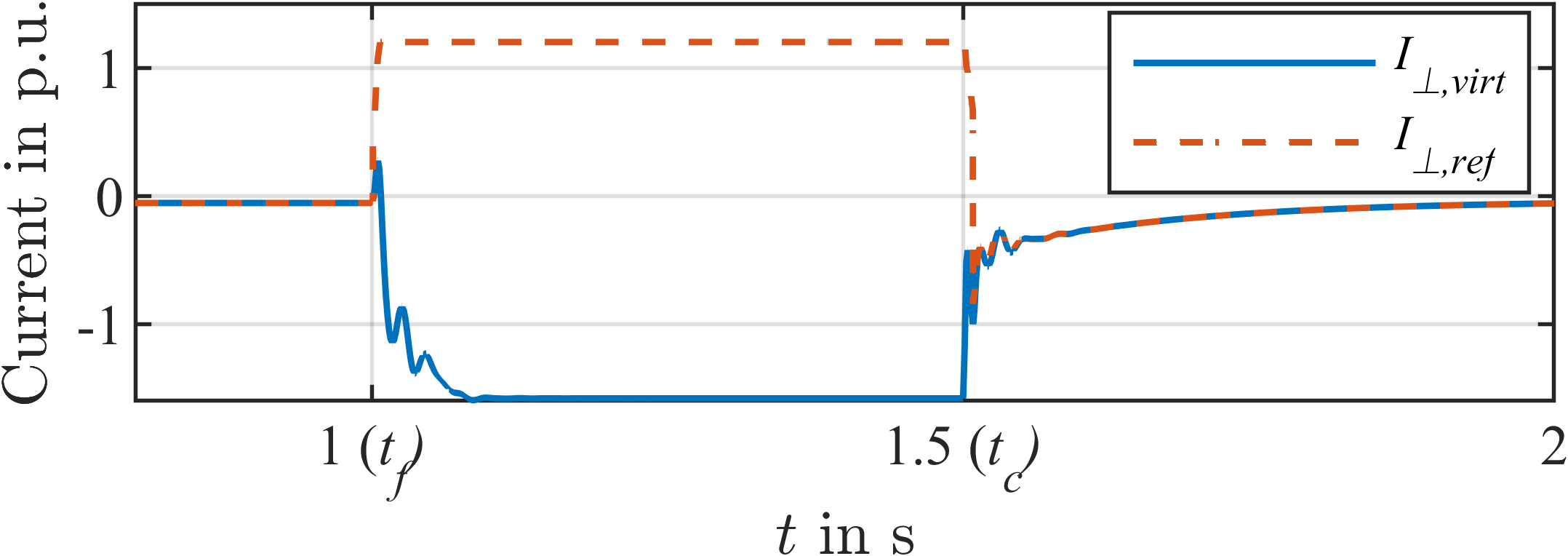}
        \caption{Case~2: orthogonal current, $I_{\perp,\mathrm{virt}}$ and $I_{\perp,\mathrm{ref}}$.}
        \label{fig:case2_iperp}
    \end{subfigure}

    \caption{Current-reference reshaping produced by the proposed limiter under the two fault severities.}
    \label{fig:currents_balanced}
\end{figure*}

\begin{figure}[!t]
    \centering
    \begin{subfigure}[b]{\linewidth}
        \centering
        \includegraphics[width=.9\linewidth]{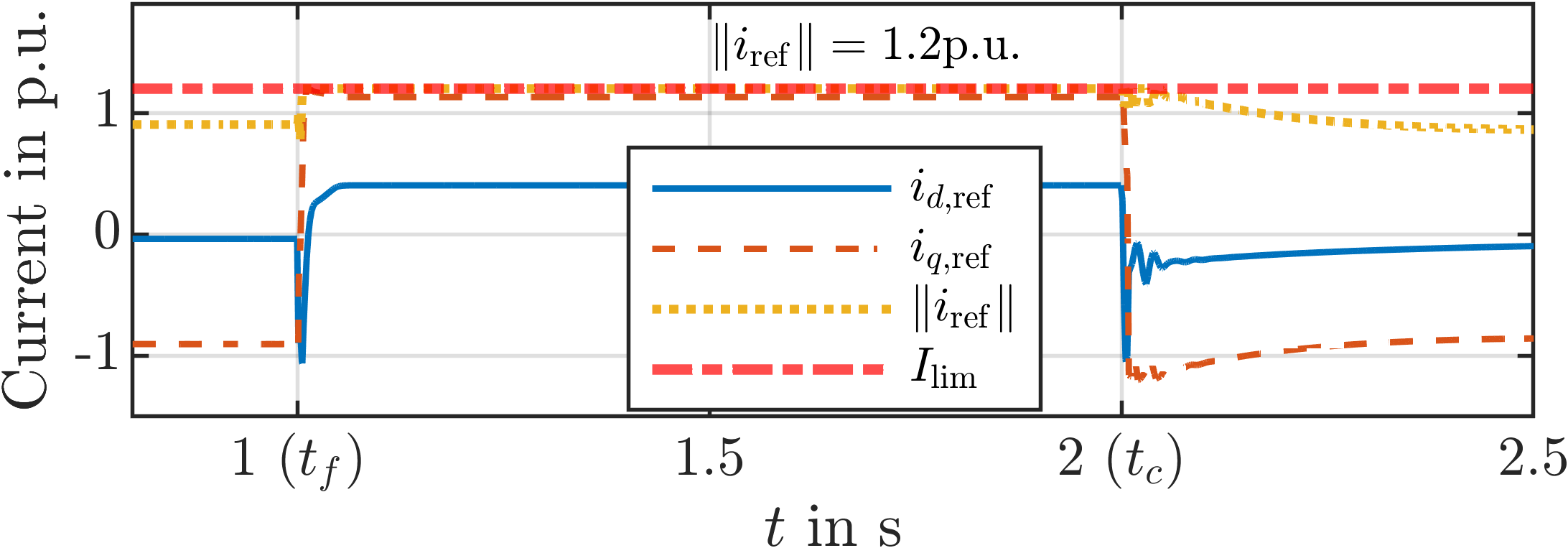}
        \caption{Case~1: $dq$ current reference and magnitude $\|\bm{i}_{\mathrm{ref}}\|$.}
        \label{fig:case1_idq}
    \end{subfigure}

    \vspace{0.4em}

    \begin{subfigure}[b]{\linewidth}
        \centering
        \includegraphics[width=.9\linewidth]{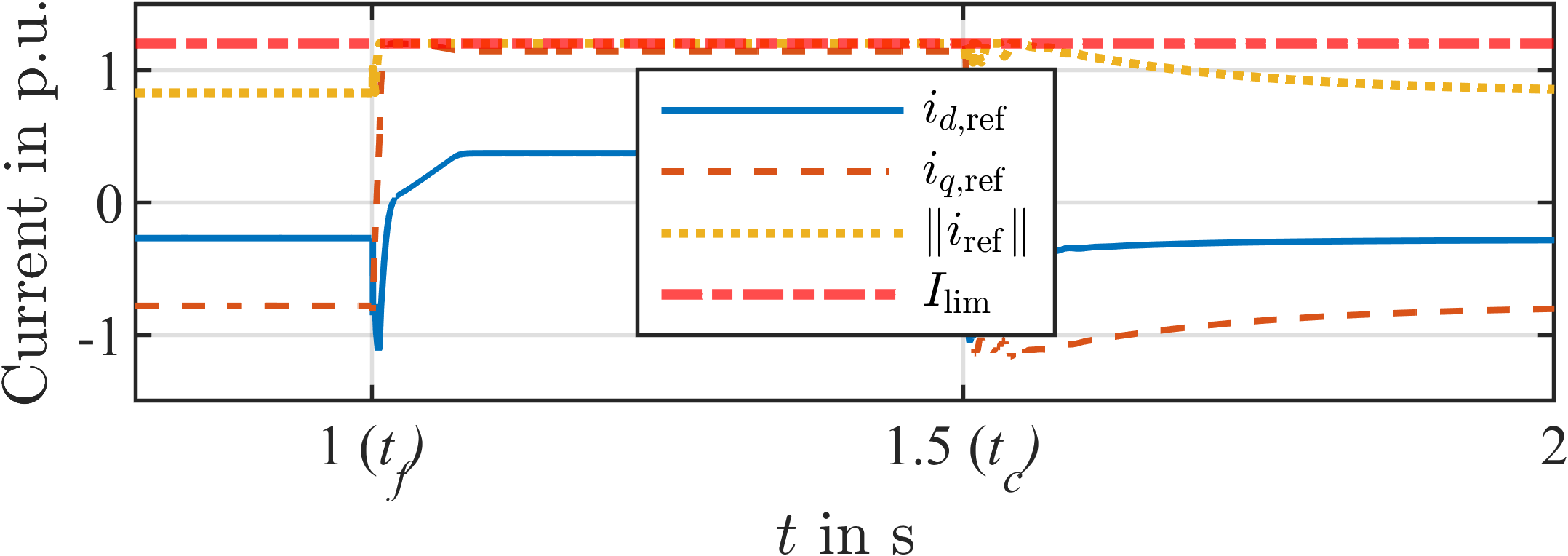}
        \caption{Case~2: $dq$ current reference and magnitude $\|\bm{i}_{\mathrm{ref}}\|$.}
        \label{fig:case2_idq}
    \end{subfigure}

    \caption{Feasible $dq$ current reference produced by the proposed limiter.}
    \label{fig:tidq_balanced}
\end{figure}

The results demonstrate that the proposed limiter operates across two qualitatively distinct regimes: in Case~1 the hard current limit is non-binding and the allocation is determined entirely by the LVRT policy, whereas in Case~2 the hard limit acts as the active constraint and reactive priority dictates how the available capacity is allocated. In both regimes the sign of the orthogonal component is reversed relative to the unconstrained virtual current, confirming that the limiter operates by direction redefinition rather than by magnitude attenuation alone. Throughout the $500~\mathrm{ms}$ fault interval, the synchronverter remains synchronized; verification against full grid-code voltage--time ride-through envelopes is deferred to the journal extension.

Brief overcurrent transients are observable at fault clearance ($t_c=1.5~\mathrm{s}$), lasting under $10~\mathrm{ms}$. These are physical consequences of the terminal-voltage step response and lie outside the algebraic control horizon of any reference-mapping limiter; they require complementary hardware-level protection and are not addressed by the proposed method.

\section{Conclusions}
\label{sec:conclusions}
This paper proposed a PCC-voltage-attached current limiter that reshapes the synchronverter virtual current into a feasible reference without requiring a PLL or a PCC-voltage-aligned $dq$ frame. The method rests on a frame-invariant decomposition of the virtual current into voltage-parallel and voltage-orthogonal components via instantaneous projection onto the measured PCC voltage vector. Sag-dependent schedules de-load the active component and command grid-code-compliant reactive injection, while an algebraic feasibility stage guarantees $\|\bm{i}_{\mathrm{ref}}\|\le I_{\lim}$ via circular scaling in normal operation and reactive-priority allocation during LVRT, with deep-sag safeguards. Two complementary fault severities were considered: a moderate sag in which the LVRT policy alone determines the allocation, and a deep sag in which the hard current limit binds and the available capacity is redirected toward voltage support. In both regimes the orthogonal current component is redefined in sign through the LVRT policy, confirming that the limiter operates by direction reshaping rather than magnitude attenuation alone.

The present formulation addresses balanced three-phase faults. Negative-sequence support under unbalanced faults requires a sequence-domain extension of the voltage-attached construction together with per-phase hard-limit enforcement; this extension is currently under development together with hardware-in-the-loop validation and the study of inner-loop and weak-grid interactions.

\end{document}